\RequirePackage{fix-cm}
\documentclass[11pt,onecolumn,a4paper]{article}
\usepackage[T1]{fontenc}
\usepackage[top=22mm,bottom=22mm,left=25mm,right=25mm]{geometry}
\usepackage{mathptmx}
\usepackage[scaled=0.90]{helvet}
\usepackage{amsmath,amssymb,amsfonts}
\usepackage{graphicx}
\usepackage{booktabs}
\usepackage{authblk}
\usepackage[super,sort&compress,comma]{natbib}
\usepackage[hidelinks]{hyperref}
\usepackage{needspace}

\makeatletter
\renewcommand{\section}{\@startsection{section}{1}{\z@}%
  {-14pt \@plus -3pt \@minus -2pt}%
  {4pt}%
  {\sffamily\bfseries\fontsize{12}{14}\selectfont}}
\renewcommand{\subsection}{\@startsection{subsection}{2}{\z@}%
  {-10pt \@plus -2pt \@minus -2pt}%
  {3pt}%
  {\sffamily\bfseries\fontsize{10.5}{12.5}\selectfont}}
\long\def\@makecaption#1#2{%
  \vskip 8pt
  {\fontsize{9.5}{12}\selectfont\noindent\textbf{#1\hspace{3pt}\textbar}\hspace{4pt}#2\par}
  \vskip 4pt}

\renewcommand\@biblabel[1]{#1.}
\renewenvironment{thebibliography}[1]
     {\section*{\refname}%
      \list{\@biblabel{\@arabic\c@enumiv}}%
           {\settowidth\labelwidth{\@biblabel{#1}}%
            \leftmargin\labelwidth
            \setlength{\labelsep}{0.6em}%
            \advance\leftmargin\labelsep
            \setlength{\itemsep}{3pt}%
            \setlength{\parsep}{0pt}%
            \fontsize{9.5}{12}\selectfont
            \usecounter{enumiv}%
            \let\p@enumiv\@empty
            \renewcommand\theenumiv{\@arabic\c@enumiv}}%
      \sloppy
      \clubpenalty4000
      \@clubpenalty \clubpenalty
      \widowpenalty4000%
      \sfcode`\.\@m}
     {\def\@noitemerr
       {\@latex@warning{Empty `thebibliography' environment}}%
      \endlist}
\makeatother

\title{\sffamily\bfseries\fontsize{17}{21}\selectfont First observation of an H-dibaryon state\\ between the $\Lambda\Lambda$ and $\Xi^- p$ thresholds}
\author[1]{Woo~Seung~Jung}
\author[2]{Byung~Min~Kang}
\author[1,3]{Yudai~Ichikawa}
\author[2,*]{Jung~Keun~Ahn}
\author[4]{Bernd~Bassalleck}
\author[2]{Sung~Wook~Choi}
\author[5]{Manami~Fujita}
\author[6]{Takeshi~Harada}
\author[1]{Shoichi~Hasegawa}
\author[3]{Shuhei~Hayakawa}
\author[7]{Sang~Hoon~Hwang}
\author[8]{Kenneth~Hicks}
\author[1,6]{Ken'ichi~Imai}
\author[3]{Yuji~Ishikawa}
\author[3]{Shunsuke~Kajikawa}
\author[3]{Kento~Kamada}
\author[9]{Shin~Hyung~Kim}
\author[3]{Tomomasa~Kitaoka}
\author[10]{Jaeyong~Lee}
\author[11]{Jong~Won~Lee}
\author[3,12]{Koji~Miwa}
\author[3]{Taito~Morino}
\author[1]{Fumiya~Oura}
\author[3]{Tamao~Sakao}
\author[1]{Hiroyuki~Sako}
\author[3]{Masayoshi~Saito}
\author[1]{Susumu~Sato}
\author[12]{Toshiyuki~Takahashi}
\author[1,3]{Hirokazu~Tamura}
\author[1]{Kiyoshi~Tanida}
\author[3,12]{Mifuyu~Ukai}
\author[3]{Shunsuke~Wada}
\author[1]{Takeshi~O.~Yamamoto}
\author[2]{Seongbae~Yang}

\affil[1]{Advanced Science Research Center, Japan Atomic Energy Agency, Tokai 319-1195, Japan}
\affil[2]{Department of Physics, Korea University, Seoul 02841, Republic of Korea}
\affil[3]{Department of Physics, Tohoku University, Sendai 980-8578, Japan}
\affil[4]{Department of Physics \& Astronomy, University of New Mexico, Albuquerque, NM 87131, USA}
\affil[5]{Department of Physics, The University of Tokyo, Tokyo 113-0033, Japan}
\affil[6]{Department of Physics, Kyoto University, Kyoto 606-8502, Japan}
\affil[7]{Korea Research Institute of Standards and Science, Daejeon 34113, Republic of Korea}
\affil[8]{Department of Physics \& Astronomy, Ohio University, Athens, OH 45701, USA}
\affil[9]{Department of Physics, Kyungpook National University, Daegu 41566, Republic of Korea}
\affil[10]{Department of Physics and Astronomy, Seoul National University, Seoul 08826, Republic of Korea}
\affil[11]{Department of Physics Education, Jeonbuk National University, Jeonju 54896, Republic of Korea}
\affil[12]{Institute of Particle and Nuclear Studies, High Energy Accelerator Research Organization (KEK), Tsukuba 305-0801, Japan}
\affil[*]{Corresponding author. E-mail: \texttt{ahnjk@korea.ac.kr}}
\date{\vspace{-12pt}}

\begin{document}
\maketitle
\noindent\rule{\textwidth}{0.5pt}\par\vspace{4pt}
{\bfseries\noindent Understanding how quantum chromodynamics organizes multiquark systems, particularly those containing six quarks, remains a central challenge in hadron physics.
The H-dibaryon, a hypothetical flavor-singlet state composed of two up, two down, and two strange quarks, remains experimentally unconfirmed.
At high energies, numerous reaction channels can produce multiple strangeness and baryon combinations, making it challenging to identify a signal unique to the H-dibaryon.
To address this, we employ kaon-induced reactions on carbon nuclei at 1.8 GeV$/c$, which selectively yield a single $S=-2$ system in the final state, allowing a clean
measurement of the $\Lambda\Lambda$ invariant-mass spectrum with minimal background using the J-PARC E42 detector.
We observe a narrow resonance-like structure between the $\Lambda\Lambda$ and $\Xi N$ thresholds.
A Breit--Wigner fit yields a mass of
$2250.6\pm1.5\text{ (stat.)}{}^{+0.2}_{-0.3}\text{ (sys.)}~\mathrm{MeV}/c^2$
and an intrinsic width of
$9.4\pm4.3\text{ (stat.)}{}^{+1.6}_{-1.0}\text{ (sys.)}~\mathrm{MeV}$.
The observed structure has an asymptotic local significance of $6.1\sigma$
and an estimated global significance of $5.6\sigma$.
These findings provide new experimental input for theoretical descriptions of the H-dibaryon and offer insight into the role of strangeness in multiquark dynamics.\par}
\vspace{4pt}\noindent\rule{\textwidth}{0.5pt}\par

\noindent The observation of exotic hadrons such as tetraquarks \cite{Choi:2003ue,LHCb:2020X3872lineshape,LHCb:2022TccDiscovery} and pentaquarks \cite{LHCb:2015yax,LHCb:2019kea} has renewed interest
in how quantum chromodynamics (QCD) binds quarks into systems beyond conventional mesons and baryons.
Among these, the H-dibaryon ($uuddss$, isospin $I=0$, spin-parity $J^P=0^+$, strangeness $S=-2$) has been a subject of theoretical and experimental studies since it was first predicted
by Jaffe in 1977 \cite{Jaffe:1976yi,Jaffe:1976ih}. Although many searches have been carried out\cite{Ahn:1998,Yoon:2007,Belle:2013sba,ALICE:2015mpp}, the H-dibaryon has not yet been observed.
Including strange quarks in these systems expands the possible quantum numbers and encourages further investigation beyond ordinary hadrons.

Early predictions suggested that the H-dibaryon could be deeply bound, with a mass about $80~\mathrm{MeV}/c^2$ below the $\Lambda\Lambda$ threshold ($2231.4~\mathrm{MeV}/c^2$)\cite{Jaffe:1976yi}.
However, the discovery of the double-$\Lambda$ hypernucleus $^{~~6}_{\Lambda\Lambda}\mathrm{He}$ in the NAGARA event\cite{Takahashi:2001nm} set a lower mass limit of $m_H > 2223.7~\mathrm{MeV}/c^2$
at the 90\% confidence level, making a deeply bound H-dibaryon unlikely but leaving open the possibility of a weakly bound or unbound state.

\begin{figure*}[t]
  \centering
  \IfFileExists{figures/fig1.pdf}{\includegraphics[width=\textwidth]{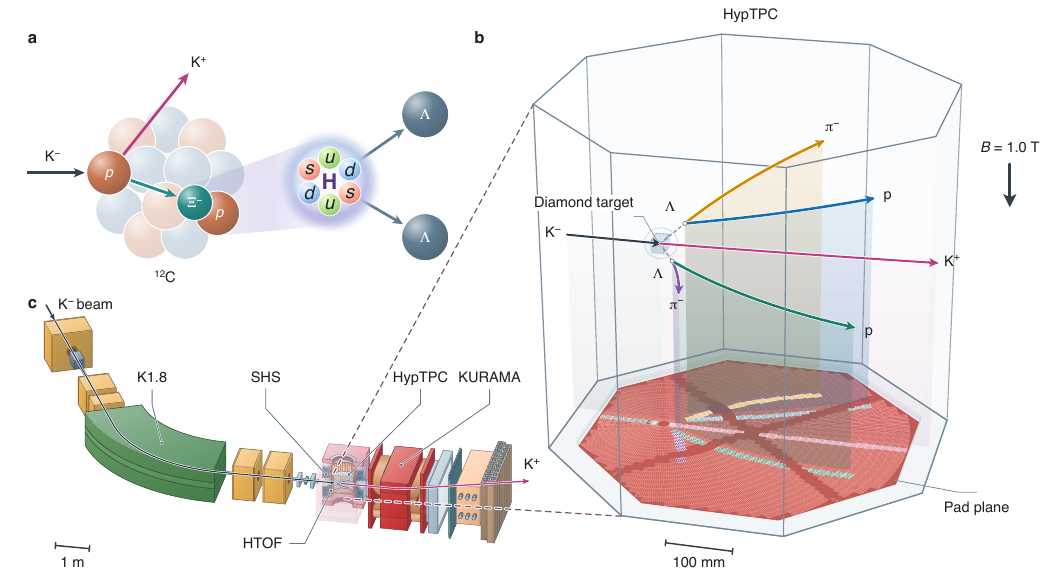}}{}
  \caption{\textbf{H-dibaryon production and detection in the J-PARC E42 experiment.} \textbf{a}, Illustration of a possible H-dibaryon production mechanism in the $^{12}\mathrm{C}(K^-,K^+\Lambda\Lambda)X$ reaction, proceeding through the two-proton process $K^-pp\rightarrow K^+H$. A $\Xi^-$ produced via $K^-p\rightarrow K^+\Xi^-$ interacts with a second proton to form the H-dibaryon, which subsequently decays into $\Lambda\Lambda$. \textbf{b}, The reaction takes place in a diamond target embedded in the Hyperon Time Projection Chamber (HypTPC), operated in a 1.0~T magnetic field. Charged-particle trajectories from the two $\Lambda\rightarrow p\pi^-$ decays and their corresponding projections onto the pad plane are shown.
  \textbf{c},~Schematic of the E42 apparatus (see Methods) showing the incident $K^-$ beam and an~outgoing~$K^+$~trajectory.}
  \label{fig:experiment_overview}
\end{figure*}

\begingroup
\emergencystretch=2em
Near the $\Lambda\Lambda$ threshold, the interactions among the $\Lambda\Lambda$, $\Xi N$ ($2254\text{--}2260~\mathrm{MeV}/c^2$, with $N$ denoting a nucleon),
and $\Sigma\Sigma$ (${\sim}2386~\mathrm{MeV}/c^2$) channels are important for understanding the possible existence and properties of the H-dibaryon \cite{Haidenbauer:2016}.
Early quark-model calculations predicted a narrow resonance just below the $\Xi N$ threshold\cite{Oka:1987}. NPLQCD calculations found evidence for a bound H-dibaryon at a pion mass above its physical value\cite{Beane:2011zpa,Beane:2012dibaryons}. A chiral effective field theory analysis matched to this result indicated that the state could survive as a $\Lambda\Lambda$ resonance below the $\Xi N$ threshold at physical hadron masses\cite{Haidenbauer:2011H}. At next-to-leading order, chiral effective field theory calculations yielded an inelastic virtual state near the $\Xi N$ threshold\cite{Haidenbauer:2016}. Recent coupled-channel HAL QCD calculations find weak $\Lambda\Lambda$ attraction but stronger attraction in the $I=0,\ J^P=0^+$ $\Xi N$ channel\cite{Sasaki:2019qnh}. An analysis using these interactions yields a virtual pole just below the $n\Xi^0$ threshold and describes the measured $\Lambda\Lambda$ and $p\Xi^-$ femtoscopic correlations\cite{Kamiya:2022,ALICE:2019eol,ALICE:2019hVG}. Whether this pole remains virtual at the physical point requires further study\cite{Sasaki:2019qnh}.\par
\endgroup

At high energies, Belle\cite{Belle:2013sba} and ALICE\cite{ALICE:2015mpp} searched for the H-dibaryon near the $\Lambda\Lambda$ threshold,
and BESIII\cite{BESIII:2023clq} searched for it above the $\Xi^-p$ threshold. None found convincing evidence. Kaon-induced $(K^-,\allowbreak K^+)$ reactions on nuclear targets provide a way to selectively study
the $\Xi^-p$--$\Lambda\Lambda$ system. By tagging the outgoing $K^+$, we select events with only a single $S=-2$ system in the final state,
reducing background from other processes and enabling a clearer measurement of the $\Lambda\Lambda$ invariant-mass spectrum.
Previous experiments at KEK-PS (E224 and E522) \cite{Ahn:1998,Yoon:2007} used this method with carbon targets and reported an enhancement near the $\Lambda\Lambda$ threshold,
but did not establish whether it arose from a resonance. Further measurements with improved statistics and resolution are needed to address this question.

Here, we present new results from the J-PARC E42 experiment, where we measured the $\Lambda\Lambda$ invariant-mass spectrum in the $^{12}\mathrm{C}(K^-,\allowbreak K^+\Lambda\Lambda)X$ reaction.
In the mass region between the $\Lambda\Lambda$ and $\Xi N$ thresholds,
we observe a narrow resonance-like structure. This finding provides new evidence for a near-threshold H-dibaryon coupled to the $\Lambda\Lambda$ and $\Xi N$ channels.

\section*{$\Lambda\Lambda$ invariant-mass spectroscopy}
The J-PARC E42 experiment was conducted to investigate double-strangeness production in kaon-induced reactions on carbon nuclei at a beam momentum of $1.8$ GeV$/c$.
The experimental apparatus enables precise identification of the $^{12}\mathrm{C}(K^-,\allowbreak K^+\Lambda\Lambda)X$ reaction channel, with
a possible H-dibaryon production mechanism illustrated in Fig. \ref{fig:experiment_overview}a.
Forward $K^+$ mesons were measured using the KURAMA spectrometer \cite{Jung:2025} (Fig.~\ref{fig:experiment_overview}c), while a diamond target was positioned within the Hyperon Time Projection Chamber (HypTPC) \cite{Kim:2019hyptpc},
which provided nearly $4\pi$ solid-angle coverage for charged-particle tracking (Fig.~\ref{fig:experiment_overview}b).
Two $\Lambda\to p\pi^-$ decays were reconstructed from four charged tracks and their spatially separated decay vertices.
A mass-constrained kinematic fit was applied to each $p\pi^-$ pair, improving the momentum resolution of the reconstructed $\Lambda$ particles.
This approach provides the sensitivity and precision needed for an unambiguous study of multi-strangeness systems.

The pair invariant mass $m(\Lambda\Lambda)$ was calculated from the fitted $\Lambda$ momenta.
We check the kinematic fit by comparing data and simulation for the pull distributions of the daughter-track momentum magnitude $p$ and angles $\theta,\phi$.
Each pull is the difference between fitted and measured values divided by the uncertainty of that difference.

The $\Xi^-p$ and $\Lambda\Lambda$ channels share the charged final state $pp\pi^-\pi^-$.
Thus, incorrect track assignments can cause $\Xi^-p$ events to mimic
$\Lambda\Lambda$ candidates. We distinguish the channels with a template-likelihood fit
to reconstructed hyperon masses, decay times and kinematic-fit quality, which assigns
each event a $\Lambda\Lambda$ probability used in the spectral fit (see Methods and Extended Data Fig.~1).
The fit assigns 1{,}244 events to the $\Lambda\Lambda$ component.
The reconstructed mass distributions before and after subtraction of the $\Xi^-p$ contribution
are shown in Extended Data Fig.~\ref{fig:ed_lambda_masses}.

\begin{figure*}[!ht]
  \centering
  \IfFileExists{figures/fig2.pdf}{\includegraphics[width=0.96\textwidth]{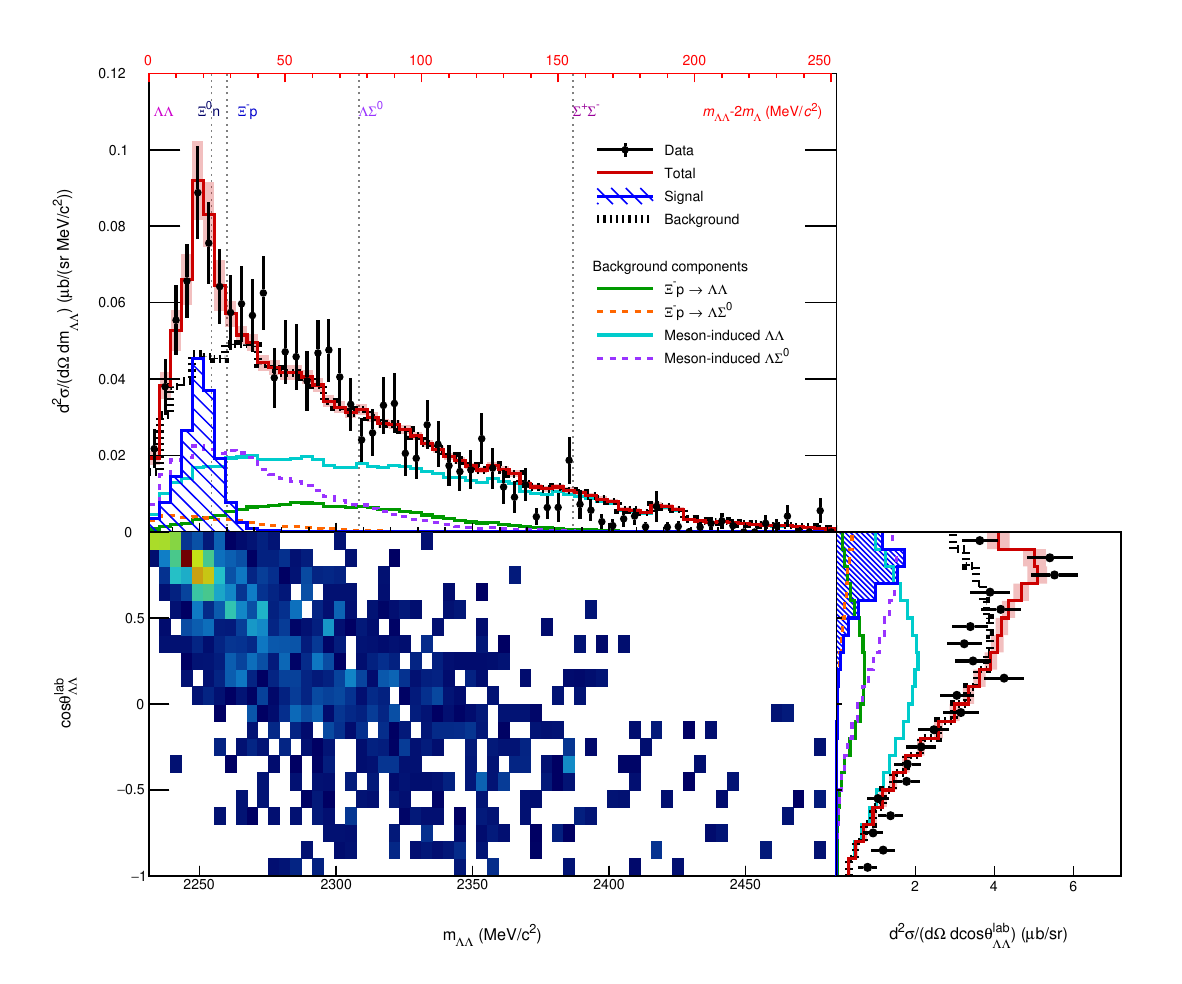}}{}
  \caption{\textbf{Joint invariant-mass and opening-angle distribution of $\Lambda\Lambda$ pairs with one-dimensional projections.} The $m(\Lambda\Lambda)$--$\cos\theta_{\Lambda\Lambda}^{\rm lab}$ distribution in the $^{12}\mathrm{C}(K^-,K^+\Lambda\Lambda)X$ reaction is shown after statistical separation of $\Xi^-p$ contamination and efficiency correction. Here $\theta_{\Lambda\Lambda}^{\rm lab}$ is the opening angle between the two $\Lambda$ momenta in the laboratory frame. The mass and opening-angle projections are placed above and to the right, respectively. The upper axis gives the mass relative to the $\Lambda\Lambda$ threshold. Curves show the total fit, signal and background components. Error bars indicate statistical uncertainties in the data, and the shaded red bands represent one-standard-deviation statistical uncertainties in the fitted projections.}
  \label{fig:mass_angle_distribution}
\end{figure*}

The $\Lambda\Lambda$ invariant-mass spectrum exhibits an enhancement near $2250~\mathrm{MeV}/c^2$ (Fig.~\ref{fig:mass_angle_distribution}).
Simulations with a generated pair mass of $2250~\mathrm{MeV}/c^2$ give a mass resolution of
\mbox{$\sigma_{m(\Lambda\Lambda)}\simeq1.9~\mathrm{MeV}/c^2$}.

Near-threshold $\Lambda\Sigma^0$ pairs have little relative momentum; if the photon from
$\Sigma^0\to\Lambda\gamma$ is undetected, their decay can produce a structure near
the $\Lambda\Lambda$ threshold.

Physical-background templates for $\Xi^-$-induced conversion and meson-induced two-step production of
$\Lambda\Lambda$ and $\Lambda\Sigma^0$ pairs were obtained
from intranuclear-cascade simulations\cite{Nara:1997inc},
followed by detector simulation and data-matched reconstruction and selection (see Methods).
The signal is modeled by a Breit--Wigner lineshape.

Signal and background yields are determined with a simultaneous extended
maximum-likelihood fit to the signal region
between the $\Lambda\Lambda$ and $\Xi^-p$ thresholds and an adjacent higher-mass sideband.
In reconstructed $m(\Lambda\Lambda)$, these regions cover approximately
$2231.4$--$2259.4$ and $2259.4$--$2499.4~\mathrm{MeV}/c^2$, respectively.
The fit uses the joint distribution of $m(\Lambda\Lambda)$ and
$\cos\theta_{\Lambda\Lambda}^{\rm lab}$ in both regions,
where $\theta_{\Lambda\Lambda}^{\rm lab}$ is the laboratory-frame opening angle
between the $\Lambda$ momenta. In the sideband, the fit also includes the kaon momentum transfer,
$q_{KK}^{\rm lab}$, which distinguishes the production kinematics of $\Lambda\Lambda$
and $\Lambda\Sigma^0$ pairs and is unaffected by the subsequent $\Sigma^0$ decay.
We restrict its use as a fit observable to the sideband to limit sensitivity to the assumed H-dibaryon production kinematics.
Shared background parameters, together with the production-yield constraints,
enable the sideband kinematics to constrain the overall $\Lambda\Sigma^0$ yield and hence its feed-down contribution
in the signal region.\par

The fit yields $N_H=103\pm20\text{ (stat.)}{}^{+8}_{-7}\text{ (sys.)}$ reconstructed signal events ({Table~\ref{tab:fit_results}}). \par

The Breit--Wigner fit yields a mass of
\[
\begin{aligned}
m_H &= 2250.6\pm1.5\text{ (stat.)}{}^{+0.2}_{-0.3}\text{ (sys.)}~\mathrm{MeV}/c^2,
\end{aligned}
\]
and an intrinsic width of
\[
\begin{aligned}
\Gamma_H &= 9.4\pm4.3\text{ (stat.)}{}^{+1.6}_{-1.0}\text{ (sys.)}~\mathrm{MeV}.
\end{aligned}
\]

\noindent The fitted mass lies above the $\Lambda\Lambda$ threshold but below both $\Xi N$ thresholds;
the joint statistical profile of mass and width is shown in Extended Data Fig.~\ref{fig:ed_bw_mass_width}.
The angle-averaged signal cross section for $0^\circ\le\theta_{KK}<14^\circ$ in the laboratory frame, integrated over the fitted region,
is $\sigma_H=0.67\pm0.13\text{ (stat.)}\pm0.06\text{ (sys.)}~\mu\mathrm{b}/\mathrm{sr}$. Here, $\theta_{KK}$ is the angle between the incident $K^-$ and outgoing $K^+$ momenta.\par

\begingroup
\emergencystretch=2em
\brokenpenalty=10000
\clubpenalty=10000
The preference for a Breit--Wigner signal component is assessed using the profile-likelihood-ratio statistic
$q_0=-2\ln(L_{B,\max}/L_{S+B,\max})$\cite{Cowan:2011},
where $L_{B,\max}$ and $L_{S+B,\max}$ are the maximized likelihoods
under the background-only and signal-plus-background hypotheses, respectively.
The background parameters are optimized independently under each hypothesis.
The observed statistic, $q_0=37.51$,
corresponds to an asymptotic local significance of $6.1\sigma$
at the fitted mass and width.
The look-elsewhere effect over signal mass and width is assessed using
background-only pseudo-experiments.
Extrapolating the resulting test-statistic tail yields a global $p$-value of
$p_{\mathrm{global}}=9.6\times 10^{-9}$,
corresponding to an estimated global significance of $5.6\sigma$ (see Methods).
Systematic shifts in the fit results and in $q_0$ are summarized in Extended Data Table~\ref{tab:fit_systematics}.\par
\endgroup

\begin{table}[!htbp]
\centering

\sffamily\fontsize{8.5}{11}\selectfont
\setlength{\tabcolsep}{3pt}
\renewcommand{\arraystretch}{1.2}
\caption{\textbf{Breit--Wigner and Flatt\'{e} fit results.}
Statistical (stat.) and total systematic (sys.) uncertainties are reported.
For the Flatt\'{e} fit, statistical uncertainties are
nominal 68\% profile intervals. The dagger marks the lower boundary of the mass scan.
$\Gamma_{\Lambda\Lambda}(m_f)$ denotes the partial width at the nominal mass; FWHM,
full width at half maximum, refers to the intrinsic $\Lambda\Lambda$ mass distribution.}
\label{tab:fit_results}

\normalsize
\setlength{\tabcolsep}{8pt}
\renewcommand{\arraystretch}{1.35}

\begin{tabular}{@{}lccc@{}}
\toprule
Parameter & Value & Stat. & Total sys. \\
\midrule
\multicolumn{4}{@{}l}{\textbf{Breit--Wigner}} \\
$N_H$ (events)
 & $103$
 & $\pm20$
 & ${}^{+8}_{-7}$ \\
$m_H$ (MeV/$c^2$)
 & $2250.6$
 & $\pm1.5$
 & ${}^{+0.2}_{-0.3}$ \\
$\Gamma_H$ (MeV)
 & $9.4$
 & $\pm4.3$
 & ${}^{+1.6}_{-1.0}$ \\
$\sigma_H$ ($\mu\mathrm{b}/\mathrm{sr}$)
 & $0.67$
 & $\pm0.13$
 & $\pm0.06$ \\
\midrule
\multicolumn{4}{@{}l}{\textbf{Flatt\'e}} \\
$m_f$ (MeV/$c^2$)
 & $2237.9$
 & $[2231.4^{\dagger},\,2251.2]$
 & ${}^{+5.5}_{-10.6}$ \\
$R=g_{\Xi N}/g_{\Lambda\Lambda}$
 & $2.02$
 & ${}^{+1.77}_{-2.02}$
 & ${}^{+0.44}_{-0.43}$ \\
$\Gamma_{\Lambda\Lambda}(m_f)$ (MeV)
 & $15.4$
 & ${}^{+16.5}_{-15.4}$
 & ${}^{+2.8}_{-23.1}$ \\
FWHM (MeV/$c^2$)
 & $9.8$
 & ${}^{+6.0}_{-3.2}$
 & ${}^{+1.0}_{-0.6}$ \\
\bottomrule
\end{tabular}
\end{table}

\begingroup
\emergencystretch=2em
\widowpenalty=10000
\clubpenalty=10000
\brokenpenalty=10000
\leavevmode
To account for the nearby thresholds, we also fit the data with an isospin-zero Flatt\'{e}
parameterization\cite{Flatte:1976} that couples the $\Lambda\Lambda$, $\Xi^0n$
and $\Xi^-p$ channels (see Methods).
The background model and production-yield constraints are kept as in the nominal Breit--Wigner fit,
while the free background and signal parameters are reoptimized.
The fit yields the Flatt\'{e} mass parameter, $m_f$, the coupling ratio
$R\equiv g_{\Xi N}/g_{\Lambda\Lambda}$, and the $\Lambda\Lambda$ partial width
$\Gamma_{\Lambda\Lambda}(m_f)$ evaluated at $m=m_f$ as
{
\[
\begin{aligned}
m_f &= 2237.9{}^{+13.3}_{-6.5\,\dagger}\text{ (stat.)}{}^{+5.5}_{-10.6}\text{ (sys.)}~\mathrm{MeV}/c^2,\\
R &= 2.02{}^{+1.77}_{-2.02}\text{ (stat.)}{}^{+0.44}_{-0.43}\text{ (sys.)},\\
\Gamma_{\Lambda\Lambda}(m_f) &= 15.4{}^{+16.5}_{-15.4}\text{ (stat.)}{}^{+2.8}_{-23.1}\text{ (sys.)}~\mathrm{MeV}.
\end{aligned}
\]
}

\begin{figure}[!t]
  \centering

  \IfFileExists{figures/fig3.pdf}{\includegraphics[width=87.25mm]{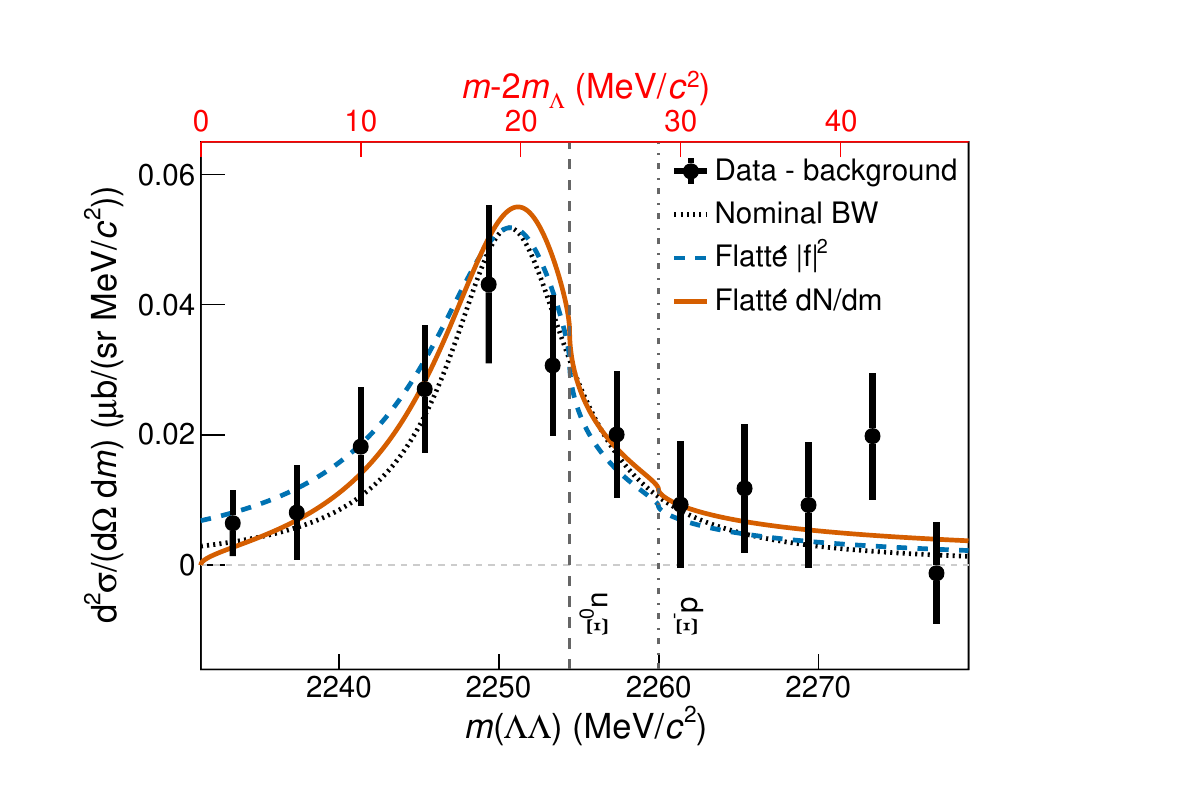}}{}

  \caption{\textbf{Breit--Wigner and Flatt\'e lineshapes.} Background-subtracted $\Lambda\Lambda$ mass spectrum; error bars denote statistical uncertainties.
The intrinsic Breit--Wigner lineshape, the Flatt\'{e} intensity $|f|^2$,
and the $\Lambda\Lambda$ mass spectrum $k_{\Lambda\Lambda}|f|^2$ are calculated from
the corresponding best-fit parameters before the detector response is applied.
The Breit--Wigner curve uses the nominal fitted mass, width and signal cross section.
All curves are normalized over the common interval, $2231.4$--$2279.4~\mathrm{MeV}/c^2$,
to their corresponding fitted signal cross sections; the two Flatt\'e curves therefore have equal integrals.
Here, $f$ denotes the coupled-channel amplitude.
Gray dashed and dash-dotted vertical lines mark the $\Xi^0n$ and $\Xi^-p$ thresholds, respectively.
The upper axis gives the mass relative to the $\Lambda\Lambda$ threshold.
}
  \label{fig:flatte_results}
\end{figure}

\noindent The best-fitting coupled-channel Flatt\'{e} lineshape peaks below both $\Xi N$ thresholds,
at $2251.2~\mathrm{MeV}/c^2$ (Fig.~\ref{fig:flatte_results}).
Its intrinsic $\Lambda\Lambda$ mass spectrum has a full width at half maximum (FWHM)
of $9.8~\mathrm{MeV}/c^2$,
compared with the nominal Breit--Wigner width,
$\Gamma_H\simeq9.4~\mathrm{MeV}$ (Table~\ref{tab:fit_results}).

To isolate the effect of coupling to the $\Xi N$ channels, we repeat the Flatt\'{e} fit with
$g_{\Xi N}=0$, retaining the $\Lambda\Lambda$ threshold dependence. The resulting
Flatt\'{e} mass parameter $m_f\simeq2250.1~\mathrm{MeV}/c^2$
is close to the Breit--Wigner mass. Allowing the $\Xi N$ coupling improves the likelihood modestly,
with $q_{\rm coupling}=0.53$ (see Methods).

We scan the Flatt\'{e} mass parameter, $m_f$, from the $\Lambda\Lambda$ threshold across
the $\Xi^0n$ and $\Xi^-p$ thresholds to higher masses. Variations in the couplings can compensate for
changes in $m_f$, producing a broad minimum in the negative log-likelihood.
The nominal 68\% profile-likelihood interval for $m_f$ (see Methods)
extends to the lower scan boundary and has an upper endpoint of $2251.2~\mathrm{MeV}/c^2$, below the $\Xi^0n$ threshold.
Profile intervals and boundary notation are given in Table~\ref{tab:fit_results}.\par
\endgroup

\Needspace{6\baselineskip}
\section*{Discussion}

\begingroup
\emergencystretch=2em
\widowpenalty=10000
\brokenpenalty=10000
\leavevmode

At the Breit--Wigner mass, the $\Lambda\Lambda$ strong-decay channel is open,
whereas both $\Xi N$ channels are closed. Nevertheless, coupling to these closed channels
can modify the $\Lambda\Lambda$ lineshape. This energy region also overlaps with
predictions for $\Lambda\Lambda$ resonances from quark models and chiral effective field theory
\cite{Oka:1987,Haidenbauer:2011H}.\par

The best-fit coupling ratio, $R\simeq2$,
indicates a stronger coupling to $\Xi N$ than to $\Lambda\Lambda$.
This pattern is consistent with the SU(3) flavor-singlet state, in which
the $\Xi N$ and $\Lambda\Lambda$ components have relative weights
of $4:1$\cite{Haidenbauer:2011H}, and with HAL QCD calculations that find strong $\Xi N$
attraction near the physical point in the same $I=0, {}^1S_0$ channel \cite{Sasaki:2019qnh}.\par

In summary, we observe a near-threshold peak in the $\Lambda\Lambda$ invariant-mass spectrum,
just below the $\Xi^0n$ threshold. The peak has a global significance of
$5.6\sigma$ in the Breit--Wigner analysis.
A coupled-channel Flatt\'{e} analysis further constrains the relative couplings
to the $\Lambda\Lambda$ and $\Xi N$ channels.
Together, these results provide compelling experimental evidence for the H-dibaryon, a six-quark state sought for decades, with a mass between the $\Lambda\Lambda$ and $\Xi N$ thresholds.\par
\endgroup

\clearpage
\noindent{\sffamily\bfseries\fontsize{14}{16}\selectfont Methods}\par
\vspace{4pt}

\subsection*{Experimental setup and event selection}
This measurement uses data from the J-PARC E42 experiment, collected with a $1.82~\mathrm{GeV}/c$ $K^-$ beam at the K1.8 beamline\cite{Takahashi:2012,Agari:2012,Jung:2025}.
The synthetic diamond target had dimensions of $2\times3\times2~\mathrm{cm}^3$
(height, width and beam-direction thickness), with a density of $3.223~\mathrm{g/cm^3}$.
The incident and outgoing kaons were measured using the K1.8 and KURAMA spectrometers, respectively.
Surrounding the target, the Superconducting Hyperon Spectrometer (SHS) comprised
a $1.0~\mathrm{T}$ superconducting dipole magnet\cite{Ahn:2022magnet},
the HypTPC\cite{Kim:2019hyptpc} and the Hyperon Time-of-Flight (HTOF) array\cite{Jung:2019htof}.
The trigger required at least two HTOF hits, including one from the outgoing $K^+$.
Details of the apparatus, beam identification and standard kaon-reconstruction procedures are
given in ref.~\citenum{Jung:2025}.

Outgoing $K^+$ candidates were identified by requiring the reconstructed mass-squared value,
calculated from momentum, path length and time of flight,
to lie within $3\sigma$ of the kaon mass-squared peak.
We required the laboratory angle between the incident $K^-$ and outgoing $K^+$
to satisfy $0^\circ\le\theta_{KK}<14^\circ$.
The primary reaction vertex was determined from the point of closest approach of the two kaon tracks.

The missing mass and the $\Xi^-$ excitation energy are defined as
\begin{equation}
\begin{aligned}
M_{\rm miss}^2 &= \bigl(E_{K^-}+M({}^{12}\mathrm{C})-E_{K^+}\bigr)^2 - |\mathbf{p}_{K^-}-\mathbf{p}_{K^+}|^2, \\
E_\Xi &= M_{\rm miss}-M({}^{11}\mathrm{B})-M_{\Xi^-}.
\end{aligned}
\end{equation}
Here, $E_{K^\pm}$ and $\mathbf{p}_{K^\pm}$ denote the laboratory-frame energies and momenta of
the incident and outgoing kaons, respectively; $M_{\Xi^-}$ is the $\Xi^-$ mass.
The carbon and boron masses are nuclear ground-state masses. Thus, $E_\Xi=0$
marks the ground-state $\Xi^-+{}^{11}\mathrm{B}$ emission threshold. We require $E_\Xi<250~\mathrm{MeV}$ to select the $\Xi^-$ production region
and kinematically suppress contributions from
both $\Sigma\Sigma$ production and excited $\Xi$ states, particularly the $\Xi(1530)^-$.

Events were required to contain four charged tracks consistent with the $p\pi^-p\pi^-$ final state.
Candidates were selected using track-quality criteria, decay-vertex topology,
compatibility with the primary vertex and invariant-mass requirements for the intermediate
$\Lambda$ and $\Xi^-$ candidates. The full selection criteria, including minimum
reconstruction efficiencies, are summarized in Extended Data Table~\ref{tab:selection_criteria}.

\subsection*{Tracking and particle identification}
HypTPC tracks were reconstructed using the pattern-recognition procedure
described in ref.~\citenum{Jung:2025} and fitted with the GENFIT Kalman-filter
framework\cite{Hoppner:2010genfit}, including corrections for energy loss in detector material.
The detector simulation models daughter-particle energy loss using the full experimental
geometry and material distribution.

Protons and pions were identified
using the truncated mean of the lowest 80\% of the track-cluster energy-loss measurements.
Particle-identification criteria were momentum-dependent and followed ref.~\citenum{Jung:2025};
the proton-pion separation exceeded $3\sigma$ for momenta below $0.48~\mathrm{GeV}/c$.

\subsection*{Background simulations and templates}
Templates for the physical background processes were generated
using intranuclear cascade (INC) simulations\cite{Nara:1997inc}.
We considered the following primary channels leading to double-strangeness production:
\begin{enumerate}
  \item $\Xi^-$-induced conversion via $\Xi^- p \to \Lambda\Lambda$.
  \item $\Xi^-$-induced conversion with $\Sigma^0$ feed-down via $\Xi^- p \to \Lambda\Sigma^0$, followed by $\Sigma^0 \to \Lambda\gamma$.
  \item Two-step, meson-induced $\Lambda\Lambda$ production: $K^- p_1 \to m \Lambda$, followed by $m p_2 \to K^+ \Lambda$.
  \item Two-step, meson-induced $\Lambda\Lambda$ production with $\Sigma^0$ feed-down: either $K^- p_1 \to m \Sigma^0$, followed by $m p_2 \to K^+ \Lambda$, or $K^- p_1 \to m \Lambda$, followed by $m p_2 \to K^+ \Sigma^0$. In both cases, $\Sigma^0 \to \Lambda\gamma$.
\end{enumerate}
Here $m=\{\pi^0, \eta, \omega,\eta'\}$; $p_1$ and $p_2$ denote the protons involved
in the first and second reactions, respectively.

The INC simulation incorporates the measured incident $K^-$ momentum distribution
and bound-nucleon kinematics in the $^{12}\mathrm{C}$ target. In the conversion process,
a $\Xi^-$ hyperon produced in the primary reaction $K^- p \to K^+ \Xi^-$ subsequently
interacts with a second proton.
For a free proton at rest, the laboratory threshold momenta for
$\Xi^-p\to\Lambda\Sigma^0$ and $\Xi^-p\to\Sigma^0\Sigma^0$ are approximately $0.57$ and $0.96$~$\mathrm{GeV}/c$, respectively.

\begingroup
\emergencystretch=6em
The reference feed-down template assumes a constant
$\Xi^-p\to\Lambda\Sigma^0$ conversion cross section above threshold.
For comparison, we generate alternative templates
using the $\Xi^-$ momentum-dependent cross sections predicted
by chiral effective field theory ($\chi$EFT) at next-to-leading order (NLO)\cite{Haidenbauer:2016} and the ESC16 model\cite{Nagels:2020}.
In the simulations, the resulting $\Lambda\Sigma^0$ feed-down mass distribution peaks
near the $\Lambda\Lambda$ threshold; the peak position depends on the assumed cross section.
All templates are normalized to unit area.\par
\endgroup

For the reference estimate, we calculate the $\Lambda\Sigma^0/\Lambda\Lambda$ production-yield ratio
for the $\Xi^-p$ reactions by applying the two-body phase-space weight for each channel
to a shared simulated initial-state distribution.
Because $\Xi^-p\to\Lambda\Sigma^0$ lacks direct experimental constraints, we compare alternative
descriptions; the resulting yield ratios differ by up to a factor of approximately two.

\begingroup
\emergencystretch=6em
\endgroup

In the meson-induced two-step reactions, total cross sections for the primary reactions
$K^- p \to \pi^0\Lambda$ and $\pi^0\Sigma^0$ are taken from
phenomenological parameterizations\cite{Hirtz:2018}.
The $K^-p\to\pi^0\Lambda$ angular distribution is based on
bubble chamber measurements\cite{Berthon:1970}, whereas
that for $K^-p\to\pi^0\Sigma^0$ is taken
from the ANL--Osaka partial-wave analysis (PWA)\cite{Kamano:2014}.
For the secondary reactions, the $\pi^0 p\to K^+\Lambda$ and $\pi^0 p\to K^+\Sigma^0$
amplitudes are taken from the unitary coupled-channel J{\"u}lich--Bonn PWA\cite{Ronchen:2013}.

\begingroup
\emergencystretch=6em
 For the pion-mediated paths, the preselection yield ratios are
$R_{\Lambda\Sigma^0}\equiv\mathcal{Y}_{\Lambda\Sigma^0}/\mathcal{Y}_{\Lambda\Lambda}=29.5\text{--}43.6\%$ and
$R_{\Sigma^0\Lambda}\equiv\mathcal{Y}_{\Sigma^0\Lambda}/\mathcal{Y}_{\Lambda\Lambda}=38.5\text{--}45.8\%$, where $\mathcal{Y}$ denotes the production yield before detector selection
and the subscripts specify the final-state hyperons in collision order.
The ranges account for variations in the elementary total-cross-section inputs,
including alternative Bonn--Gatchina PWA solutions\cite{Matveev:2019,Sokhoyan:2015,Anisovich:2016}.
Their limited spread reflects the constraints imposed by existing elementary-reaction data. \par
\endgroup

Events from each reaction channel were propagated through the full Geant4 detector simulation\cite{Agostinelli:2003geant4} and processed with the same reconstruction and selection
as the data.
The resulting simulated response therefore incorporates detector and reconstruction efficiencies.

\subsection*{Acceptance and efficiency correction}
We evaluated detector and reconstruction efficiencies in separate maps of
laboratory-frame polar-angle cosine, $\cos\theta_i$, and momentum, $p_i$,
for the two $\Lambda$ candidates, ordered as in reconstruction.
Background Monte Carlo (MC) samples and a zero-intrinsic-width $H(2250)$ sample were combined
with fixed fractions $f_j$, determined from a reference signal-plus-background template fit to the data.
The efficiency maps are defined as
\begin{equation}
\epsilon_i(\cos\theta_i,p_i)=\frac{\sum_j f_j A_{ij}/N_j}{\sum_j f_j G_{ij}/N_j},\quad i=1,2.
\end{equation}
Here, $A_{ij}$ and $G_{ij}$ denote the reconstructed and generated counts in reaction channel $j$, and
$N_j$ is the number of generated events in that channel.
The fitted fractions are used as generated-population fractions,
without an additional correction for channel-dependent selection efficiencies.
The generated reference population is subject to $0^\circ\le\theta_{KK}<14^\circ$,
$E_\Xi<250~\mathrm{MeV}$ and at least one HTOF hit, before reconstruction and efficiency cuts.

Efficiency maps are tabulated in generated kinematics and evaluated using reconstructed kinematics.
We calculate efficiencies and weights event by event, assigning each event a first-stage weight
$w_\epsilon=1/(\epsilon_1\epsilon_2)$. The requirement $\epsilon_1\epsilon_2>0.10$ limits
this weight to $w_\epsilon<10$ and suppresses contributions from poorly reconstructed events.

Because the product of single-$\Lambda$ efficiencies does not capture all pair-reconstruction
and selection effects, we apply an additional mass-dependent correction derived from
the same MC mixture:
\begin{equation}
R_m(b)=\frac{\sum_{e\in b,\,\rm selected}w_\epsilon}{N_{\rm generated}(b)},\qquad
w^{\rm acc}=\frac{w_\epsilon}{R_m(b)}.
\end{equation}
Here, $b$ denotes a generated-pair-mass bin, and $N_{\rm generated}(b)$ is the generated yield
of the MC mixture in that bin. The numerator and denominator use identical channel fractions
and MC normalizations.
For data and reconstructed MC, the correction is applied using the reconstructed pair mass
to determine $b$. We neglect migration between generated and reconstructed mass bins and
apply the correction only in valid calibration bins. We assign $|R_m(b)-1|$, measured in the first-stage
MC closure test, as the relative systematic uncertainty of the efficiency correction.

For invariant-mass bin $k$ of width $\Delta m_k$, we calculate the acceptance-weighted angle-averaged cross section as\cite{Jung:2025}
\begin{equation}
\begin{aligned}
\left\langle\frac{d^2\sigma}{d\Omega\,dm}\right\rangle_k
&=\frac{A}{N_A(\rho x)}\frac{1}{N_{\rm beam}\,\Delta m_k\,\mathcal{B}_{\Lambda}^{2}} \\
&\quad\times\sum_{e\in k}\frac{w^{\Lambda\Lambda}w^{\rm acc}}{\Delta\Omega\,\varepsilon}.
\end{aligned}
\label{eq:mll_cross_section}
\end{equation}
Here, $A$ is the molar mass of carbon, $N_A$ is Avogadro's constant, and
$\rho$ and $x$ are the target density and thickness; $N_{\rm beam}$ denotes the number of incident
$K^-$ used for normalization.
The branching fraction $\mathcal{B}_{\Lambda}$ for $\Lambda\to p\pi^-$ is squared because
both $\Lambda$ decays are reconstructed.
The component weight $w^{\Lambda\Lambda}$ is determined by the likelihood-based separation
described below and is unity for exclusive $\Lambda\Lambda$ candidates.
The solid-angle acceptance $\Delta\Omega\equiv\Delta\Omega_{0^\circ-14^\circ}$ is the KURAMA acceptance for $0^\circ\le\theta_{KK}<14^\circ$, evaluated event by event as a function of the $K^+$ momentum
and run. The factor $\varepsilon$ accounts for the remaining beam-transport, target-interception, kaon-reconstruction, particle-identification, survival, trigger and data-acquisition efficiencies.

\subsection*{Mass reconstruction and resolution}
Each $\Lambda\to p\pi^-$ candidate was subjected to a one-constraint (1C) kinematic fit in which
the $p\pi^-$ invariant mass was constrained to the Particle Data Group (PDG) value of the $\Lambda$ mass\cite{Navas:2024pdg, Jung:2025}. The $\Lambda\Lambda$ invariant mass was calculated
from the fitted four-momenta, using the constrained mass for each $\Lambda$,
in both data and simulation.

For a generated $\Lambda\Lambda$ mass of $2250~\mathrm{MeV}/c^2$,
the simulated mass-response distribution has a fitted Gaussian width of
$\sigma_{m(\Lambda\Lambda)}=1.87\pm0.21~\mathrm{MeV}/c^2$.
We estimated the uncertainty due to non-Gaussian tails from the change in the fitted width when varying the Gaussian fit range.

\subsection*{$\Lambda\Lambda$ and $\Xi^-p$ likelihood separation}
Of the 1{,}718 candidates, 980 satisfy
both reconstruction hypotheses and enter the likelihood-mixture fit;
the remaining 738 are reconstructed only as $\Lambda\Lambda$ candidates.
The $\Lambda\Lambda$ component includes resonant and nonresonant production.
For each ambiguous event $i$, the template density under hypothesis $\mathcal{H}\in\{\Lambda\Lambda,\Xi^-p\}$ is
\begin{equation}
\begin{aligned}
\mathcal{L}_{\mathcal{H},i}
&=P_{\mathcal{H}}^{\rm mass}(s_{\Lambda,i},m_{\Xi^-,i}) \\
&\quad\times P_{\mathcal{H}}^\tau(t_{{\rm short},i},t_{{\rm long},i}) \\
&\quad\times P_{\mathcal{H}}^{\rm fit}(c_{\Xi,i},c_{\Lambda,i}).
\end{aligned}
\end{equation}
The binned templates are derived from simulated events subjected to the same reconstruction
and selection as the data. Correlations are retained within each variable pair, while
the product assumes independence among the three variable groups.

The mass factor $P_{\mathcal{H}}^{\rm mass}$ is a two-dimensional distribution in the sum of the unconstrained candidate masses, $s_\Lambda=m(p_1\pi_1^-)+m(p_2\pi_2^-)$,
and the reconstructed cascade mass $m_{\Xi^-}=m(\Lambda\pi_b^-)$ (Extended Data Fig.~1),
where $\pi_b^-$ denotes the decay pion under the cascade hypothesis.
The variable $s_\Lambda$ is distinct from the $\Lambda\Lambda$ pair invariant mass used in
the spectroscopy analysis.

The decay-time factor $P_{\mathcal{H}}^{\tau}$ is defined in terms of the shorter and longer reconstructed $\Lambda$ proper
times, $t_{\rm short}=\min(t_{\Lambda_1},t_{\Lambda_2})$ and $t_{\rm long}=\max(t_{\Lambda_1},t_{\Lambda_2})$.
In $\Xi^-p$ events, the accompanying proton and decay pion can form a $\Lambda$ candidate
with a reconstructed proper time near zero.
We therefore group all entries with $t_{\rm short}<0.10~\mathrm{ns}$ into a single bin,
retaining the dependence on $t_{\rm long}$.

We define the binary indicators $c_\Xi$ and $c_\Lambda$ that equal one
when $p_\Xi\le0.01$ and $\min(p_{\Lambda_1},p_{\Lambda_2})\le0.01$, respectively, and zero otherwise.
Here, $p_\Xi$ and $p_{\Lambda_1},p_{\Lambda_2}$ denote the cascade- and $\Lambda$-fit $p$-values.
The fit-compatibility factor $P_{\mathcal{H}}^{\rm fit}$ is based on the joint probabilities of these categories in simulation.

We determine the $\Lambda\Lambda$ fraction $f_{\Lambda\Lambda}$ in the ambiguous sample
by maximizing the non-extended likelihood, $\prod_{i=1}^{980}\ell_i(f_{\Lambda\Lambda})$, where
\begin{equation}
\ell_i(f_{\Lambda\Lambda})=f_{\Lambda\Lambda}\mathcal{L}_{\Lambda\Lambda,i}
 +(1-f_{\Lambda\Lambda})\mathcal{L}_{\Xi^-p,i}.
\end{equation}
The fitted fraction is $\hat f_{\Lambda\Lambda}=0.5163\pm0.0190\text{ (stat.)}$.
Adding the 738 candidates reconstructed only under the $\Lambda\Lambda$ hypothesis gives a total yield of $\hat N_{\Lambda\Lambda}=738+980\hat f_{\Lambda\Lambda}\simeq1244$.

For each ambiguous candidate, the posterior probability of the $\Lambda\Lambda$ component
is given by the fitted mixture fraction and the component likelihoods:
\begin{equation}
w_i^{\Lambda\Lambda}=\frac{\hat f_{\Lambda\Lambda}\mathcal{L}_{\Lambda\Lambda,i}}{\ell_i(\hat f_{\Lambda\Lambda})},
\qquad w_i^{\Xi^-p}=1-w_i^{\Lambda\Lambda}.
\end{equation}
For the 738 candidates reconstructed only under the $\Lambda\Lambda$ hypothesis,
we assign $w_i^{\Lambda\Lambda}=1$ and $w_i^{\Xi^-p}=0$.
Component distributions are formed using these event-level weights;
the cross-section spectrum additionally includes the acceptance and efficiency corrections described above.

Under the $\Xi^-p$ hypothesis, we combine the identified $\Lambda\to p\pi^-$ candidate
with the other pion to reconstruct the $\Xi^-$ candidate.
The remaining $p\pi^-$ pair comprises the accompanying proton and the pion assigned to
$\Xi^-\to\Lambda\pi^-$; under the $\Lambda\Lambda$ hypothesis,
it forms the second $\Lambda$ candidate. In Extended Data Fig.~1, the joint distribution of $s_\Lambda$ and $m_{\Xi^-}$ and its projections are compared with the fitted $\Lambda\Lambda$ and $\Xi^-p$ MC contributions.

\subsection*{Extended likelihood and Breit--Wigner fit}
\begingroup
\emergencystretch=2em
The signal region is chosen to study the mass interval between the $\Lambda\Lambda$ and
$\Xi^-p$ thresholds and covers approximately $2231.4\text{--}2259.4~\mathrm{MeV}/c^2$ in reconstructed mass. The adjacent sideband extends to approximately $2499.4~\mathrm{MeV}/c^2$, covering the higher-mass phase space sampled by the analysis.\par
\endgroup

In both regions, the fit uses the joint distribution of $m(\Lambda\Lambda)$
and $\cos\theta_{\Lambda\Lambda}^{\rm lab}$. In the sideband, we include the kaon momentum transfer,
$q_{KK}^{\rm lab}=|\mathbf{p}_{K^-}-\mathbf{p}_{K^+}|$, as a third observable
to distinguish direct $\Lambda\Lambda$ production from $\Lambda\Sigma^0$ feed-down.

After further selection, including the efficiency cuts, $n=1{,}088$ candidates remain in the combined fit region.
The extended likelihood is
\begin{equation}
\begin{aligned}
L(\mu,\boldsymbol{\eta})={}&\frac{\mu^n e^{-\mu}}{n!}\prod_{i=1}^{n}
\Bigl[w_i^{\Lambda\Lambda}P_{\Lambda\Lambda,b_i}(\boldsymbol{\eta})\\
&\qquad +(1-w_i^{\Lambda\Lambda})P_{\Xi^-p,b_i}\Bigr].
\end{aligned}
\label{eq:signal_extended_likelihood}
\end{equation}
Here, $\mu$ is the expected total number of candidates and $b_i$ denotes the analysis bin
containing candidate $i$. The template probabilities,
$P_{\Lambda\Lambda,b}$ and $P_{\Xi^-p,b}$, are each normalized over the combined signal
and sideband regions.
The $\Lambda\Lambda$ model includes the signal and physical backgrounds;
its parameters $\boldsymbol{\eta}$ are the signal fraction $f_H$ within the selected $\Lambda\Lambda$ component, the signal mass $m_H$, the intrinsic width $\Gamma_H$ and
background-composition parameters shared between the two regions.
In the nominal fit, the classification probabilities $w_i^{\Lambda\Lambda}$ defined above
and the $\Xi^-p$ template are fixed.

For meson-induced production, we constrain the feed-down yields from $\Sigma^0$ production
in the first or second collision relative to meson-induced $\Lambda\Lambda$ production.
The two production-yield ratios vary independently over the ranges given above.

In the nominal fit, the $\Xi^-p$-induced $\Lambda\Sigma^0/\Lambda\Lambda$ production-yield ratio
is fixed to the phase-space reference value.
In each case, we convert the production-yield constraints into constraints on the selected component
yields using the relative detection efficiencies.

We construct the signal template by convolving a Breit--Wigner lineshape with
the reconstructed Monte Carlo response, interpolated linearly between samples
generated at different masses with zero intrinsic width. The response accounts for mass resolution,
correlations among the fitted observables and signal leakage into the sideband.

The signal yield, $N_H$, is the expected number of selected, reconstructed signal events
in the fitted region, estimated as $\hat N_H=\hat f_H\sum_{i=1}^{n}w_i^{\Lambda\Lambda}$.
We obtain the signal cross section, $\sigma_H$, by integrating the efficiency-corrected fitted signal
over the combined signal and sideband regions, with the same angular averaging
and normalization used for the invariant-mass spectrum.

\begingroup

\emergencystretch=2em
\begin{samepage}
\subsection*{Coupled-channel Flatt\'e fit}
The Flatt\'e fit uses the same data, background templates and production-yield constraints as the nominal Breit--Wigner fit. We reoptimize the free background-composition parameters
together with the signal parameters using the extended likelihood defined above.

The coupled-channel signal is described by an isospin-zero Flatt\'e amplitude\cite{Flatte:1976}. In units with $c=1$,
\begin{equation}
f(m)=\left[m-m_f+\frac{i}{2}\left\{
g_{\Lambda\Lambda}k_{\Lambda\Lambda}(m)+g_{\Xi N}\bar{k}_{\Xi N}(m)
\right\}\right]^{-1}.
\end{equation}
Here, $m$ is the true pair mass, $m_f$ is the nominal mass, and $g_{\Lambda\Lambda}$ and $g_{\Xi N}$
are dimensionless couplings. The $\Xi^0n$ and $\Xi^-p$ charge channels share the coupling $g_{\Xi N}$. We calculate the center-of-mass momentum $k_{ab}(m)$ for each two-baryon channel $ab$
using physical hadron masses, and define $\bar{k}_{\Xi N}=(k_{\Xi^0n}+k_{\Xi^-p})/2$.
Below each channel threshold, its momentum is continued to a positive imaginary value.\par
\end{samepage}

The intrinsic $\Lambda\Lambda$ mass spectrum is proportional to $k_{\Lambda\Lambda}(m)|f(m)|^2$ and is folded with the Monte Carlo response. The signal lineshape is integrated over the true $\Lambda\Lambda$ invariant mass from the $\Lambda\Lambda$ threshold to $2279.4~\mathrm{MeV}/c^2$, using Monte Carlo response distributions simulated at masses from $2232$ to $2280~\mathrm{MeV}/c^2$ and interpolated between adjacent simulated masses. The partial width at the nominal mass is $\Gamma_{\Lambda\Lambda}(m_f)=g_{\Lambda\Lambda}k_{\Lambda\Lambda}(m_f)$.
We determine the full width at half maximum (FWHM) from the intrinsic spectrum,
before the detector response convolution.

We determine statistical intervals for $m_f$, $R=g_{\Xi N}/g_{\Lambda\Lambda}$, $\Gamma_{\Lambda\Lambda}(m_f)$ and the FWHM
by fixing each quantity in turn and profiling over the remaining fit parameters.
The nominal 68\% profile intervals satisfy $-2\ln(L_{\rm prof}/L_{\max})\leq1$,
where $L_{\rm prof}$ is the maximum likelihood at the fixed parameter value and
$L_{\max}$ is the global maximum.
The allowed ranges are $2231.4\leq m_f\leq2279.4~\mathrm{MeV}/c^2$ and $R\geq0$.
To test the coupling to the $\Xi N$ channel, we compare fits
with $g_{\Xi N}=0$ and $g_{\Xi N}\geq0$, using the same data, signal true-mass range
and background constraints. In both fits, we reoptimize $m_f$, $g_{\Lambda\Lambda}$
and all other free parameters. With $\mathrm{NLL}=-\ln L$, the likelihood improvement is $q_{\rm coupling}=2(\mathrm{NLL}_0-\mathrm{NLL}_{\rm free})$, where $\mathrm{NLL}_0$ and $\mathrm{NLL}_{\rm free}$ are the minimum negative log-likelihoods under the two hypotheses, respectively.\par
\endgroup

\subsection*{Systematic uncertainties}
Detection-efficiency uncertainties were evaluated by refitting the data with Gaussian variations of the efficiency and closure inputs, retaining correlations from shared calibration inputs. The same variations were propagated consistently to the fitted response and the cross-section corrections. The central 68\% interval of the resulting shifts was used.

Classification probabilities were recalculated by varying the fitted mixture fraction within its statistical and boundary uncertainties combined in quadrature. The boundary uncertainty was determined from the largest positive and negative shifts obtained by varying the proper-time boundary between $0$ and $0.20~\mathrm{ns}$.

\begingroup
\emergencystretch=2em

The background-model systematic uncertainty was evaluated by refitting the data with the alternative $\Lambda\Sigma^0$ templates and their associated production-yield constraints defined above.

The signal mass response was broadened and narrowed according to the resolution uncertainty quoted above. For each of the background, classification and mass-response uncertainties, we took the largest shift from the nominal value in each direction. If all variations shifted the result in the same direction, we assigned zero uncertainty in the opposite direction.\par
\endgroup

Assuming the four sources to be independent, we added their upward and downward contributions separately in quadrature to obtain the total systematic uncertainties in the signal yield, mass, width and cross section.

For each variation, both the signal-plus-background and background-only hypotheses were refitted to determine the change in $q_0$. The shifts in the signal parameters, cross section and $q_0$ are summarized in Extended Data Table~\ref{tab:fit_systematics}. For the Flatt\'e fit, the partial width and FWHM are recalculated from the full parameter set of each varied fit.

\subsection*{Statistical significance}
\begingroup
\emergencystretch=6em

The signal significance is evaluated using the extended likelihood defined above. The profile-likelihood-ratio test statistic is
\begin{equation}
q_0(m_H,\Gamma_H)=-2\ln\frac{L_{B,\max}}{L_{S+B,\max}(m_H,\Gamma_H)},
\end{equation}
where $L_{B,\max}$ is the maximum likelihood under the back\-ground-only hypothesis ($N_H=0$), and $L_{S+B,\max}(m_H,\Gamma_H)$ is the maximum likelihood under the signal-plus-background hypothesis at fixed signal mass and width.\par
\endgroup

For the local test, the mass and width are fixed at the best-fit values observed in the data. With a nonnegative signal yield, the asymptotic reference distribution is $\tfrac12\delta_0+\tfrac12\chi^2_1$\cite{Chernoff:1954,Cowan:2011}. Here $\delta_0$ is a unit point mass at zero and $\chi^2_1$ is the chi-squared distribution with one degree of freedom. The fraction of background-only pseudo-experiments with $q_0\simeq0$ approached the expected 50\% as the number of events per pseudo-experiment increased. The asymptotic local significance is $Z_{\mathrm{local}}=\sqrt{q_{0,\mathrm{obs}}}$.

The global statistic $q_{\mathrm{global}}$ is the maximum of $q_0(m_H,\Gamma_H)$ over $2231.4\le m_H\le2259.9~\mathrm{MeV}/c^2$ and $1\le\Gamma_H\le15~\mathrm{MeV}$. Background parameters are reoptimized under each hypothesis.

\begingroup
\emergencystretch=2em
An ensemble of 1{,}000{,}000 pseudo-experiments was generated from the background-only fit to the data, with Poisson-distributed event counts. Each pseudo-experiment was analyzed using the same local and global tests as the data. The detector response, efficiency corrections and classification calibration were held fixed.\par
\endgroup

The upper tail of the background-only distribution of $q_{\mathrm{global}}$ was modeled by the survival function
\begin{equation}
\widehat S(q)=\widehat S(u)\exp[-\widehat\kappa(q-u)],
\qquad q>u,
\end{equation}
with $u=6$. Here $\widehat S(u)$ is the estimated probability of exceeding $u$ and $\widehat\kappa$ is the slope fitted to the pseudo-experiment tail. The global $p$-value was obtained by extrapolating this function to the observed statistic and converted to a one-sided Gaussian significance.

\subsection*{AI declaration}
During the preparation of this work, the authors used OpenAI Codex to assist with manuscript preparation and code development. The authors reviewed and edited the resulting text, code and figures and take full responsibility for the content of the publication.

\subsection*{Data availability}
The numerical data underlying the figures and tables in this study will be made publicly available in HEPData upon publication.

\subsection*{Code availability}
The HypTPC data analysis software for the J-PARC E42 experiment is publicly available at \url{https://github.com/hyptpc/k18-analyzer/tree/e42}.

\renewcommand{\refname}{Methods references}

\begin{samepage}
\vspace{6pt}
\noindent\rule{\linewidth}{0.4pt}\par
\vspace{4pt}
{\normalsize
\noindent\textbf{Acknowledgements}
We thank the J-PARC accelerator staff for providing a stable, high-intensity proton beam 
and the Hadron Hall staff for ensuring the smooth operation of the secondary $K^-$ beam. We are also grateful to the KEK staff for developing 
and operating the SHS magnet. 
Computing resources and support were provided by the KEK Central Computer System (KEKCC). 
This work was supported by the National Research Foundation (NRF) of Korea 
(Grant Nos. 2017R1A2B2011334, 2018R1A5A1025563, 2020R1A3B2079993, RS-2024-00436392 and RS-2024-00355188)
and by MEXT/JSPS KAKENHI (Grant Nos. JP24105002, JP18H05403, JP18H03706, JP21H01097, JP21H04478, JP21H00130, JP23K20852, and JP25H01272).
\par\vspace{4pt}

\noindent\textbf{Author contributions}
J.K.A. served as spokesperson for the E42 Collaboration, with K.I. and subsequently Y.~Ichikawa serving as co-spokespersons.
J.K.A. and K.I. proposed the experiment.
W.S.J., B.M.K., Y.~Ichikawa, and J.K.A. led the core data analysis and drafted the manuscript.
K.T. contributed to the interpretation of the physics results.
W.S.J., B.M.K., and F.O. developed the offline analysis framework.
H.S., Y.~Ichikawa, S.~Hayakawa, and S.H.K. contributed to the development of the HypTPC and to its operation during the 2021 beam period.
S.~Hayakawa and S.H.K. also contributed to the HypTPC data-acquisition system and developed early-stage data-processing tools. S.H.K. co-led E42 preparations as student representative.
T.T. contributed to operating the superconducting magnet, while T.O.Y. and M.U. contributed to operating the K1.8 beamline.
All authors contributed to the experimental setup and approved the final manuscript.
\par\vspace{4pt}
\noindent\textbf{Competing interests} The authors declare no competing interests.\par\vspace{4pt}
\noindent\textbf{Additional information.} Correspondence and requests for materials should be addressed to J.~K.~Ahn.\par}
\end{samepage}

\clearpage
\onecolumn
\renewcommand{\tablename}{Extended Data Table}
\renewcommand{\theHtable}{ED.\arabic{table}}
\setcounter{table}{0}
\noindent{\sffamily\bfseries\fontsize{14}{16}\selectfont Extended Data}\par
\vspace{8pt}

\begin{table}[h!]
\centering
\sffamily\fontsize{8.5}{11}\selectfont
\setlength{\tabcolsep}{3pt}
\renewcommand{\arraystretch}{1.2}
\caption{\textbf{Topological and kinematic selection criteria for hyperon candidate reconstruction.} DCA denotes the distance of closest approach, and $L$ denotes the track length in the HypTPC. Production-vertex distances refer to the reconstructed hyperon trajectory relative to the primary reaction vertex. The $\Lambda\pi^-$ DCA and $\Xi^-$ invariant-mass requirements apply only under the $\Xi^-p$ reconstruction hypothesis.}
\label{tab:selection_criteria}
\vspace{4pt}
\begin{tabular}{@{}lll@{}}
\toprule
Decay topology / Step & Selection observable & Applied criterion \\
\midrule
Primary $(K^-, K^+)$ vertex & Vertex $Z$ tolerance to target center & $|Z_{\rm vtx}| < 150~\mathrm{mm}$ \\
Reaction kinematics & Outgoing $K^+$ lab scattering angle & $0^\circ\le\theta_{KK}<14^\circ$ \\
Kinematic boundary & $\Xi^-$ excitation energy & $E_\Xi < 250~\mathrm{MeV}$ \\
HypTPC track quality & Pad-row cluster hit multiplicity & $N_{\rm hit} \ge 6$ ($L \ge 5.4~\mathrm{cm}$) \\
Particle identification & Proton/pion energy-loss bands & Momentum-dependent selection (see Methods) \\
$\Lambda \to p \pi^-$ vertex & DCA between proton and $\pi^-$ & $\text{DCA}(p, \pi^-) < 1.0~\mathrm{cm}$ \\
$\Xi^- \to \Lambda \pi^-$ vertex & DCA between $\Lambda$ and decay $\pi^-$ & $\text{DCA}(\Lambda, \pi^-) < 1.5~\mathrm{cm}$ \\
Production vertex & Minimum 3D distance to primary vertex & $\text{DCA}_{\rm 3D} < 2.5~\mathrm{cm}$ \\
 & Vertical displacement to primary vertex & $|\Delta y| < 2.0~\mathrm{cm}$ \\
Invariant-mass windows & Reconstructed $\Lambda$ candidate mass & $|M(p\pi^-) - M_\Lambda^{\rm PDG}| < 0.10~\mathrm{GeV}/c^2$ \\
 & Reconstructed $\Xi^-$ candidate mass & $|M(\Lambda\pi^-) - M_{\Xi^-}^{\rm PDG}| < 0.10~\mathrm{GeV}/c^2$ \\
Fiducial acceptance & Single-$\Lambda$ efficiencies and their product & $\epsilon_{1,2} > 5\%$, $\epsilon_1\epsilon_2 > 10\%$ ($w_\epsilon < 10$) \\
\bottomrule
\end{tabular}
\end{table}

\begin{table}[h!]
\centering
\sffamily\fontsize{8.5}{11}\selectfont
\setlength{\tabcolsep}{3pt}
\renewcommand{\arraystretch}{1.2}
\caption{\textbf{Systematic uncertainties in the signal parameters, cross section and test statistic.} Each source entry gives the upward and downward shifts relative to the nominal result. For the Breit--Wigner fit, totals for the signal yield, mass, width and cross section are calculated separately for each direction by adding the four sources in quadrature, assuming independence. The Flatt\'e block also lists shifts in $m_f$, $R=g_{\Xi N}/g_{\Lambda\Lambda}$, $\Gamma_{\Lambda\Lambda}(m_f)$ and the intrinsic $\Lambda\Lambda$ FWHM. Evaluation procedures are described in Methods.}
\label{tab:fit_systematics}
\vspace{4pt}
\begin{tabular}{@{}lccccc@{}}
\toprule
\multicolumn{6}{@{}l}{\textbf{Breit--Wigner}} \\
\midrule
Source & $\Delta N_H$ & $\Delta m_H$ & $\Delta\Gamma_H$ & $\Delta\sigma_H$ & $\Delta q_0$ \\
 & (events) & (MeV/$c^2$) & (MeV) & ($\mu\mathrm{b}/\mathrm{sr}$) & \\
\midrule
Detection efficiency
 & ${}^{+1.00}_{-0.89}$
 & ${}^{+0.14}_{-0.18}$
 & ${}^{+0.86}_{-0.73}$
 & ${}^{+0.0362}_{-0.0356}$
 & ${}^{+0.21}_{-0.13}$ \\
$\Lambda\Sigma^0$ background model
 & ${}^{+5.08}_{-4.19}$
 & ${}^{+0.13}_{-0.05}$
 & ${}^{+1.35}_{0}$
 & ${}^{+0.0311}_{-0.0272}$
 & ${}^{+0.34}_{-3.59}$ \\
$\Lambda\Lambda$--$\Xi^-p$ classification
 & ${}^{+0.43}_{-0.43}$
 & ${}^{+0.02}_{-0.01}$
 & ${}^{+0.06}_{-0.06}$
 & ${}^{+0.0028}_{-0.0028}$
 & ${}^{+0.04}_{-0.04}$ \\
Mass resolution
 & ${}^{+5.71}_{-5.98}$
 & ${}^{+0.03}_{-0.27}$
 & ${}^{0}_{-0.62}$
 & ${}^{+0.0372}_{-0.0387}$
 & ${}^{+4.79}_{-3.57}$ \\
\midrule
Total
 & ${}^{+7.72}_{-7.37}$
 & ${}^{+0.20}_{-0.33}$
 & ${}^{+1.60}_{-0.96}$
 & ${}^{+0.0606}_{-0.0592}$
 & --- \\
\midrule
\multicolumn{6}{@{}l}{\textbf{Flatt\'e}} \\
\midrule
Source
 & \shortstack{$\Delta m_f$\\(MeV/$c^2$)}
 & \shortstack{$\Delta R$\\$R=g_{\Xi N}/g_{\Lambda\Lambda}$}
 & \shortstack{$\Delta\Gamma_{\Lambda\Lambda}(m_f)$\\(MeV)}
 & \multicolumn{2}{c}{\shortstack{$\Delta\mathrm{FWHM}$\\(MeV/$c^2$)}} \\
\midrule
Detection efficiency
 & ${}^{+3.60}_{-6.52}$
 & ${}^{+0.1445}_{-0.1823}$
 & ${}^{+0.28}_{-15.34}$
 & \multicolumn{2}{c}{${}^{+0.49}_{-0.39}$} \\
$\Lambda\Sigma^0$ background model
 & ${}^{+1.39}_{-6.52}$
 & ${}^{+0.1486}_{-0.1779}$
 & ${}^{+2.18}_{-15.35}$
 & \multicolumn{2}{c}{${}^{+0.71}_{0}$} \\
$\Lambda\Lambda$--$\Xi^-p$ classification
 & ${}^{+0.04}_{-0.04}$
 & ${}^{+0.0068}_{-0.0064}$
 & ${}^{+0.12}_{-0.12}$
 & \multicolumn{2}{c}{${}^{+0.05}_{-0.05}$} \\
Mass resolution
 & ${}^{+3.87}_{-5.24}$
 & ${}^{+0.3834}_{-0.3457}$
 & ${}^{+1.66}_{-7.81}$
 & \multicolumn{2}{c}{${}^{+0.45}_{-0.40}$} \\
\midrule
Total
 & ${}^{+5.47}_{-10.61}$
 & ${}^{+0.4359}_{-0.4295}$
 & ${}^{+2.75}_{-23.07}$
 & \multicolumn{2}{c}{${}^{+0.97}_{-0.56}$} \\
\bottomrule
\end{tabular}
\end{table}

\clearpage
\vspace{12pt}
\noindent{\sffamily\bfseries\fontsize{11}{13}\selectfont Extended Data Figures}\par
\vspace{6pt}

{\sffamily\fontsize{8.5}{11}\selectfont
\begin{center}
  \IfFileExists{figures/extended_data_fig1_likelihood_separation.pdf}{\includegraphics[width=\textwidth]{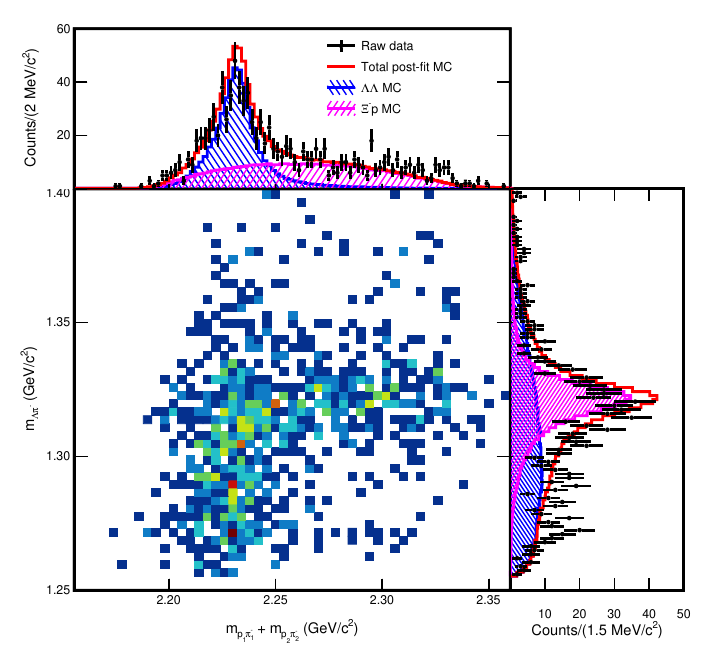}}{}
\end{center}
\vspace{-4pt}
\noindent\textbf{Extended Data Fig.~1 \textbar\ Reconstructed-mass distributions for likelihood separation.} {The color map shows the joint distribution of the sum of the two unconstrained $p\pi^-$ candidate masses, $s_\Lambda=m(p_1\pi_1^-)+m(p_2\pi_2^-)$, and the reconstructed cascade mass $m(\Lambda\pi^-)$. The projections are shown above and to the right. Black points show raw data, the red curve shows the total fitted MC distribution, and blue and magenta hatching show the $\Lambda\Lambda$ and $\Xi^-p$ MC components, respectively, normalized to their fitted yields.} Error bars indicate statistical uncertainties.\par}

\clearpage
\newcounter{extendeddatafigure}
\setcounter{extendeddatafigure}{1}
\refstepcounter{extendeddatafigure}\label{fig:ed_lambda_masses}
{\sffamily\fontsize{8.5}{11}\selectfont\emergencystretch=3em
\begin{center}
  \IfFileExists{figures/extended_data_fig2_lambda_masses.pdf}{\includegraphics[width=120mm]{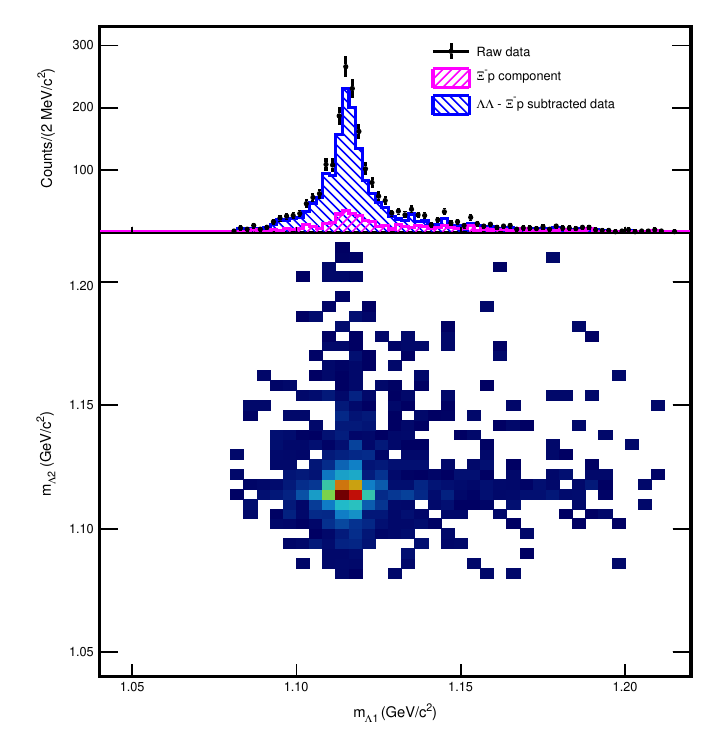}}{}
\end{center}
\vspace{-4pt}
\noindent\textbf{Extended Data Fig.~\ref{fig:ed_lambda_masses} \textbar\ Reconstructed $\Lambda$-candidate masses and $\Xi^-p$ subtraction.} The lower panel shows the posterior-weighted distribution of the two reconstructed $\Lambda$-candidate masses. The upper panel combines both candidate masses per event and shows the raw data (black points), the estimated $\Xi^-p$ component (magenta), and the $\Xi^-p$-subtracted data (blue). Error bars indicate statistical uncertainties.\par}

\clearpage
\refstepcounter{extendeddatafigure}\label{fig:ed_bw_mass_width}
{\sffamily\fontsize{8.5}{11}\selectfont\emergencystretch=3em
\begin{center}
  \IfFileExists{figures/extended_data_fig3_bw_mass_width.pdf}{\includegraphics[width=\textwidth]{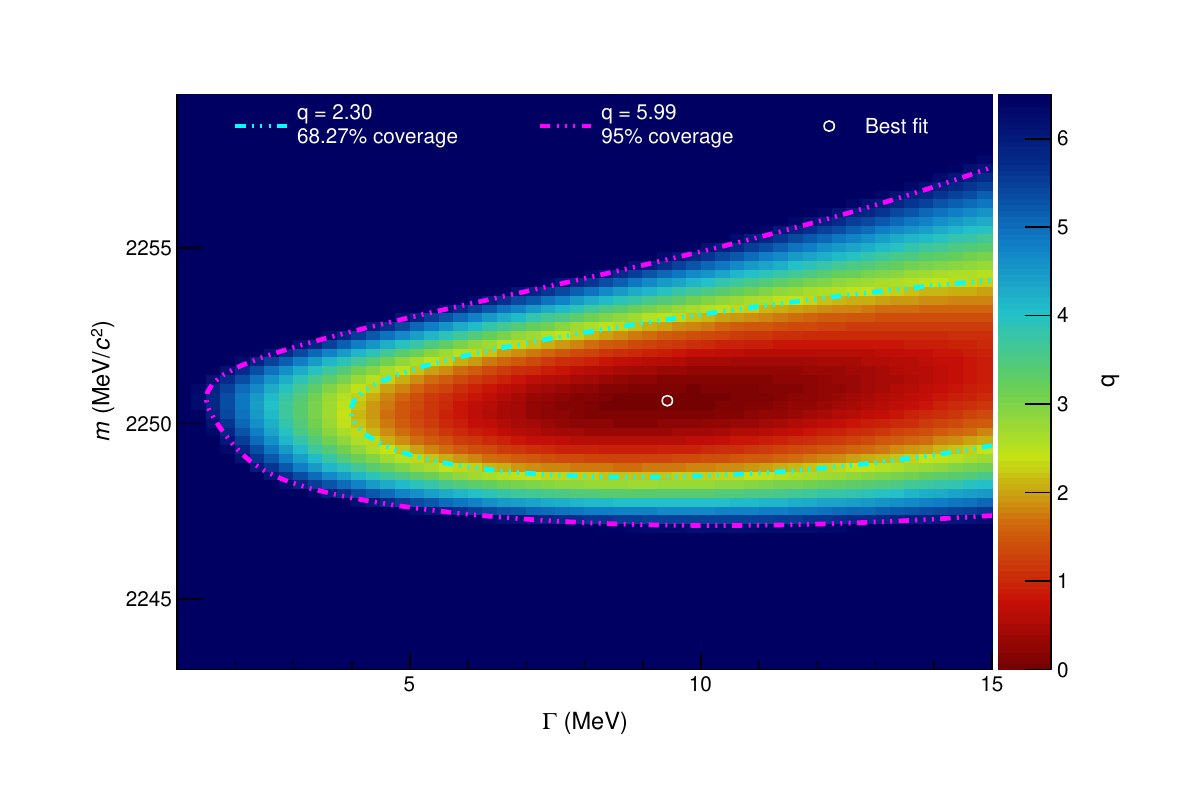}}{}
\end{center}
\vspace{-4pt}
\noindent\textbf{Extended Data Fig.~\ref{fig:ed_bw_mass_width} \textbar\ Profile likelihood for the Breit--Wigner mass and width.} The color map shows $q(m,\Gamma)=2[\mathrm{NLL}_{\mathrm{prof}}(m,\Gamma)-\mathrm{NLL}_{\mathrm{nom}}]$, where $\mathrm{NLL}=-\ln L$ and $\mathrm{NLL}_{\mathrm{nom}}$ is the nominal-fit minimum. At each point, the remaining free parameters are reoptimized. Cyan and magenta contours at $q=2.30$ and $q=5.99$ denote nominal 68.27\% and 95\% joint statistical confidence regions for two parameters under the asymptotic likelihood-ratio approximation. The white open circle marks the nominal best fit. The color scale saturates at $q=6.5$.\par}

\end{document}